\documentclass[reprint,twocolumn,showpacs,superscriptaddress,longbibliography,email,floatfix,aps,prl]{revtex4-2}

\usepackage{bbold}             
\usepackage{amsmath,amssymb}   
\usepackage{mathtools}         
\usepackage{physics}           
\usepackage{xcolor}            
\usepackage{graphicx}
\usepackage{siunitx}
\usepackage{hyperref}

\begin{document}
\title{Mixed dark states in  multilevel cavity-atom systems}
\author{Paul Haffner}
\affiliation{Institut f\"ur Theoretische Physik, Universit\"at T\"ubingen, Auf der Morgenstelle 14, 72076 T\"ubingen, Germany}
\author{Robert Mattes}
\affiliation{Institut f\"ur Theoretische Physik, Universit\"at T\"ubingen, Auf der Morgenstelle 14, 72076 T\"ubingen, Germany}
\author{Sebastian Slama}
\affiliation{Center for Quantum Science and Physikalisches Institut,
Universit\"at T\"ubingen, Auf der Morgenstelle 14, 72076 Tübingen, Germany}
\author{Igor Lesanovsky}
\affiliation{Institut f\"ur Theoretische Physik, Universit\"at T\"ubingen, Auf der Morgenstelle 14, 72076 T\"ubingen, Germany}
\affiliation{School of Physics and Astronomy and Centre for the Mathematics and Theoretical Physics of Quantum Non-Equilibrium Systems, The University of Nottingham, Nottingham, NG7 2RD, United Kingdom}
\author{Federico Carollo}
\affiliation{Dipartimento di Fisica, Sapienza Università di Roma, Piazzale Aldo Moro 5, 00185 Rome, Italy}

\begin{abstract}
Electromagnetically induced transparency (EIT) is the paradigmatic setting for the emergence of so-called dark states. The latter form when destructive interference between excitation pathways decouples the system of interest from its environment. Because of this decoupling, dark states generally manifest as pure quantum states. Here we investigate a many-body model of EIT, which can be treated analytically in the thermodynamic limit. It consists of an ensemble of interacting laser-driven three-level Rydberg atoms coupled to a driven, lossy cavity. The model features a stationary phase, a time-crystalline phase, and a regime in which atoms are in a dark state, where mean-field order parameters predict a pure stationary state. However, quantum fluctuations, described by emergent bosonic modes within the atomic ensemble, reveal that the atomic many-body dark state is in fact mixed and correlated with the cavity field. We also find entanglement between distinct emergent atomic modes, an interlevel correlation with no counterpart in ensembles of two-level atoms. Our findings could be experimentally tested with current cavity-QED setups.
\end{abstract}

\maketitle

\begin{figure}[t]
  \centering
\includegraphics{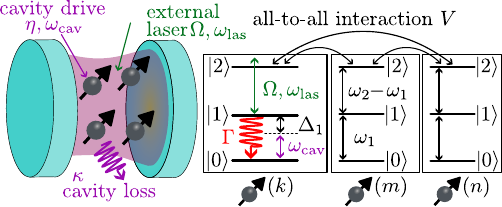}
   \caption{ 
\textbf{Cavity-atom setup with three-level atoms.} An ensemble of three-level Rydberg atoms is placed inside a single-mode cavity, characterized by the frequency $\omega_{\mathrm{cav}}$. The cavity is resonantly driven by a laser, with driving strength $\eta$, and subject to excitation losses at rate $\kappa$. Each atom is modeled by a ground state $\ket{0}$, an excited state $\ket{1}$ and a Rydberg state $\ket{2}$. The frequency of the transition $\ket{0}\to\ket{1}$ is denoted as $\omega_1$ while that of $\ket{0}\to\ket{2}$ as $\omega_2$. The cavity field couples the transition between the ground and the excited state with an effective  detuning $\Delta_1=\omega_1-\omega_{\rm cav}$. Transitions between the excited state and the Rydberg state are instead driven by a laser with Rabi frequency $\Omega$ and frequency $\omega_{\mathrm{las}}$. Atoms in the Rydberg state experience long-range interactions with strength proportional to $V$. The excited state $\ket{1}$ can decay to the ground state $\ket{0}$ with rate $\Gamma$.  
  }
  \label{Fig1}
\end{figure}

\noindent \textbf{Introduction.---}
Driven-dissipative many-body systems constitute a cornerstone of nonequilibrium physics, where the interplay between coherent driving, many-body interactions, and dissipation gives rise to phases of matter with no equilibrium counterpart~\cite{Mivehvar2021,Hernandez2024,Suarez2023,Weimer2021}.
A paradigmatic setting for exploring such phenomena is provided by cavity-atom systems [see the sketch in Fig.~\ref{Fig1}]. Here, atoms are collectively coupled to an optical mode that mediates effective long-range interactions~\cite{Dicke1954,Jaynes1963,Tavis1968,Hernandez2024,Suarez2023,Orioli2022,Gabor2023,Skulte2021}.
These platforms have enabled the observation of a broad range of nonequilibrium behavior, including  superradiant phase transitions~\cite{Baumann2010,Bastidas2012,Bohnet2012,Song2025} and time-crystalline phases~\cite{Mattes2023,Iemini2018,Carollo2022,Kongkhambut2022} characterized by asymptotic limit-cycle dynamics.  

A complementary direction of research involves Rydberg atoms, which are characterized by strong and tunable long-range interactions~\cite{Gallagher1994,Saffman2010,Browaeys2020,defenu2023}. 
Rydberg-atom platforms have enabled the experimental investigation of a number of nonequilibrium phenomena, including dissipative time crystals~\cite{Wu2024,Jiao2025,Liu2024,Wadenpfuhl2023} (see also theoretical work in Refs.~\cite{Wang2025,Russo2025}).
The limit cycles observed in these experiments arise from the multilevel structure of the atoms and are absent in any effective description based on two-level atoms~\cite{Wadenpfuhl2023, Wu2024}. However, how quantum effects and correlations emerge in such systems, and how they shape the properties of their nonequilibrium phases, remains  an open question. Addressing it requires models in which effects beyond mean field can be treated analytically. 

In this work, we introduce a cavity-atom model, consisting of interacting three-level Rydberg atoms coupled to an optical cavity (see Fig.~\ref{Fig1}), which can be treated exactly in the thermodynamic limit. 
Analyzing the dynamics of the order parameters, we show that the system displays a stationary phase, a time-crystalline phase, and a regime in which quantum coherence gives rise to a dark state of the Rydberg atoms. The latter is stabilized by  a many-body quantum interference effect akin to electromagnetically induced transparency (EIT) \cite{Fleischhauer2005,Harris1990,Schmidt1996, Pritchard2010}.
Exploiting a collective description of the atom ensemble, we then analyze quantum fluctuations and correlations in the different phases~\cite{Benatti2018,Boneberg2022,
Mattes2023}.
The quantum fluctuations of the atoms are encoded in up to three emergent collective bosonic modes, which become entangled both with one another and with the cavity-field fluctuations, as we quantify through the logarithmic negativity. We further characterize nonclassical correlations beyond entanglement by means of the quantum discord.
Finally, we focus on the dark-state regime. At the level of the order parameters, the atoms are described by a pure product state. However, this is not the exact state of the quantum system in the thermodynamic limit, but rather its representation on mean-field and local observables. Quantum fluctuations provide a further set of observables to probe the nature of the quantum state. Here, we show how they reveal that the state of the atoms in the dark-state regime is in fact mixed and correlated with the cavity field.\\

\noindent \textbf{Model.---}
We consider a minimal model of a multilevel cavity-atom setup which allows for a large-scale analysis. It consists of an ensemble of $N$ three-level atoms, with ground state $\ket{0}$, excited state $\ket{1}$, and Rydberg state $\ket{2}$, confined inside a single-mode optical cavity, as shown in Fig.~\ref{Fig1}. The atom transition $\ket{1} \leftrightarrow \ket{2}$ is driven by a laser with frequency $\omega_{\rm las}$ and Rabi frequency $\Omega$, while the cavity is resonantly driven with amplitude $\eta$. The total Hamiltonian decomposes into a free and an interaction contribution, $H=H_0+H_\mathrm{int}$. In the frame rotating with the cavity frequency, the free Hamiltonian takes the form (see Supplemental Material~\cite{SM})
\begin{equation}
\begin{split}
H_0=&\sum_{k=1}^N\biggl[\Delta_1 \sigma_{11}^{(k)}+\Delta_2\sigma_{22}^{(k)}
    +\frac{\Omega}{2}\left( \sigma_{12}^{(k)}+\sigma_{21}^{(k)}\right)\biggr]\\
    +&i\eta \sqrt{N}\left(a^\dagger-a\right),
\end{split}
    \label{eq:H0}
\end{equation}
where $\sigma_{mn}=\ket{m}\!\bra{n}$ are single-atom operators and the superscript labels the corresponding atom. The bosonic operators $a^\dagger, a$  describe the cavity mode. In Eq.~\eqref{eq:H0}, $\Delta_1=\omega_1-\omega_\mathrm{cav}$ denotes the detuning between the atom transition frequency $\omega_1$ and the cavity [cf.~Fig.~\ref{Fig1}], while $\Delta_2=\omega_2-\omega_\mathrm{las}-\omega_\mathrm{cav}$ is the effective detuning associated with the Rydberg state. In the same rotating frame, the interaction Hamiltonian reads \cite{SM} 
\begin{equation}
H_\mathrm{int} = \frac{g_0}{\sqrt{N}}\sum_{k=1}^N \left(a^\dagger \sigma_{01}^{(k)}+a\sigma_{10}^{(k)}\right) 
+\frac{V}{N}\sum_{k\neq m=1}^N\sigma_{22}^{(k)}\sigma_{22}^{(m)} .
\label{eq:Hint}
\end{equation}
Here, the parameter $g_0$ characterizes the single-atom excitation-exchange coupling with the cavity, while $V$ quantifies the interaction strength between atoms occupying the Rydberg state \cite{Gallagher1994,Saffman2010}. We consider Rydberg atoms with long-range collective  interactions and the scalings  $1/\sqrt{N},1/N$, appearing in Eqs.~\eqref{eq:H0}-\eqref{eq:Hint}, ensure a well-behaved collective cavity-atom coupling and all-to-all Rydberg-atom interactions~\cite{Bastidas2012,Carollo2024,Carollo2021}. The rescaling $\sqrt{N}$ in front of the cavity drive ensures that this has non-negligible effects in the thermodynamic limit. 

The system is also subject to dissipation. One relevant process is the spontaneous decay from the excited state to the ground state, $\ket{1}\to\ket{0}$, at rate $\Gamma$. Here we neglect decay from $\ket{2}$, since its rate is much smaller in magnitude than $\Gamma,\Omega$ and $\kappa$.
The second is the loss of photons from the cavity, occurring at rate $\kappa$. Taking these processes into account, the dynamics of a system operator  $\mathcal{O}$ is governed by the equation $\dot{\mathcal{O}}(t)=\mathcal{L}_N[\mathcal{O}(t)]$, with  Lindblad generator given by 
\begin{align}
\begin{split}
\mathcal{L}_N[\mathcal{O}]
&=i[H,\mathcal{O}]+\frac{\kappa}{2}\left(a^\dagger[\mathcal{O},a]+[a^\dagger,\mathcal{O}]a \right)\\
    &+\frac{\Gamma}{2}\sum_{k=1}^N\left(\sigma_{10}^{(k)}[\mathcal{O},\sigma_{01}^{(k)}]+[\sigma_{10}^{(k)},\mathcal{O}]\sigma_{01}^{(k)}
    \right)\, .
    \label{eq:timeevol}
\end{split}
\end{align}\\

\noindent \textbf{Nonequilibrium phase diagram.---} To analyze collective properties, we consider a set of macroscopic operators consisting of the rescaled cavity operator $\alpha^N=a/\sqrt{N}$ and the sample-mean populations and coherences $m_{ij}^N=\frac{1}{N}\sum_{k=1}^N \sigma_{ij}^{(k)}$. These operators serve as useful (mean-field) order parameters in cavity-atom setups \cite{Boneberg2022,Mattes2023}. In the thermodynamic limit, $\alpha=\lim_{N\to\infty}\alpha^N$ and  $m_{ij}=\lim_{N\to\infty}m_{ij}^N$ generate a commuting algebra, and their dynamics is described by a set of nonlinear mean-field equations \cite{Carollo2021} (see Supplemental Material \cite{SM}).  

\begin{figure}[t]
  \centering
  \includegraphics[width=\columnwidth]{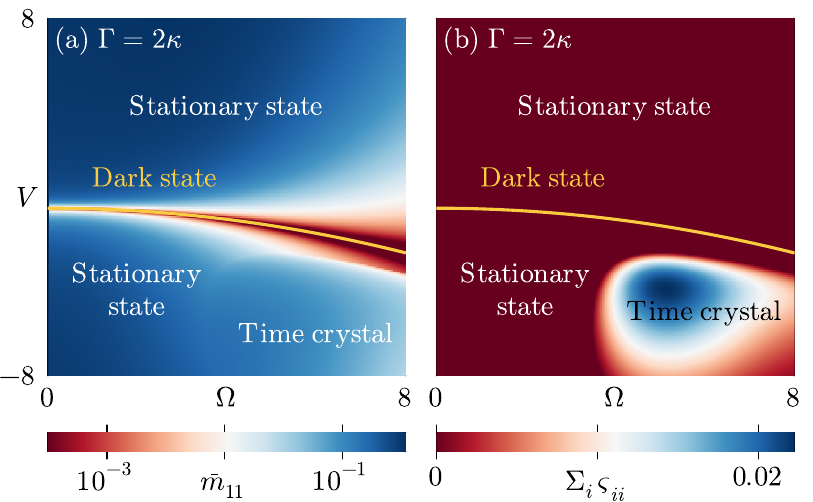}
  \caption{\textbf{Nonequilibrium phase diagram.}
  (a) Time-averaged population $\bar m_{11}$ as a function of $\Omega$ and $V$ displayed in log-scale. (b) Total temporal variance of the populations, $\sum_{i=0}^{2}\varsigma_{ii}$ (see main text), as a function of $\Omega$ and $V$. 
  The solid line indicates the dark-state condition in Eq.~\eqref{eq:V_dark}. In both panels, we have $\Gamma=2\kappa$ and $g_0=\Delta_1=\Delta_2=\eta=\kappa$. For the time average, we consider $t_{\rm fin}\kappa= 10^5 $ and $T\kappa=5000$. All atoms are initially in the ground state $\ket{0}$ and the cavity is empty.}
  \label{fig:mf-dynamics}
\end{figure}

By solving the mean-field equations, we can analyze the dynamical and stationary behavior of the system. The latter exhibits three distinct regimes, as illustrated in  Fig.~\ref{fig:mf-dynamics}. Panel (a) shows the time-averaged observable $\bar m_{ij}=\frac{1}{T}\int^{t_{\mathrm{fin}}}_{t_{\mathrm{fin}}-T} m_{ij}(t)dt$, evaluated at a sufficiently large final time $t_{\rm fin}$ over a time window of duration $T$. In particular, the figure reports the average population $\bar{m}_{11}$ of the excited state $\ket{1}$. Panel (b) displays instead the total temporal fluctuations of the populations, quantified through the sum of the variances $\varsigma_{ii}
=\frac{1}{T}\int_{t_{\rm fin}-T}^{t_{\rm fin}}
\left[m_{ii}(t)-\bar m_{ii}\right]^2 dt$.

For the parameter regimes explored here, the largest region of the phase diagram corresponds to a stationary phase, in which the system relaxes to a time-independent mixed state. Here, the atom ensemble continuously emits photons, as signalled by a finite stationary value of $\bar{m}_{11}$. 
At the same time, the cavity field is macroscopically occupied, with a finite stationary value of $\alpha$. 
Along the solid line in Fig.~\ref{fig:mf-dynamics}(a), however, the quantity $\bar{m}_{11}$ vanishes. Here, the atoms do not emit photons and, at the level of the macroscopic observables, relax to a pure stationary state. In this sense, we say that the stationary state of the atom ensemble is a dark state in this regime. The cavity, in contrast, remains bright; yet it effectively decouples from the atoms and its field takes the empty-cavity value ${\alpha}=2\eta/\kappa$.  

The existence of this Rydberg-atom dark state can be understood as follows. In the large-$N$ limit, the atom state factorizes upon considering the macroscopic operators (or generic quasi-local observables~\cite{Carollo2021,Benatti2018}). Consequently, the problem reduces to analyzing the reduced single-atom density matrix, which must be pure for a dark state. As such, we assume the state to be immune to dissipation, $\ket{\psi}=c_0\ket{0}+c_2\ket{2}$, as otherwise it would not be pure. The mean-field single-site Hamiltonian is \cite{Benatti2018}
\begin{equation}
\begin{split}
h&=\Delta_1\sigma_{11}+\Delta_{2}\sigma_{22}+\frac{\Omega}{2}(\sigma_{12}+\sigma_{21})\\
&+2V m_{22}\sigma_{22}+g_0  (\alpha \sigma_{10}+\alpha^*\sigma_{01})
\end{split} 
\label{eq:h_eff}
\end{equation}
and the condition for the state to be dark is $h\ket{\psi}=0$. Combining these observations, we find that a dark stationary state  exists when \cite{SM}
\begin{align}
V 
= -\frac{\Delta_2}{2}
\left[
\left(\frac{\Omega \kappa}{4\eta g_0}\right)^2 + 1
\right]\, .
\label{eq:V_dark}
\end{align}
This condition is highlighted by the solid line in Fig.~\ref{fig:mf-dynamics}. When it is satisfied, destructive interference between the transition pathways $\ket{2}\to\ket{1}$ and $\ket{0}\to\ket{1}$ suppresses the population of the lossy state $\ket{1}$, resembling the mechanism of electromagnetically induced transparency. For $\Omega>0$, the non-trivial dark state of the atomic subsystem can therefore only exist for a macroscopic occupation of the cavity mode, $\langle a\rangle=\sqrt{N}\alpha_D$ with $\alpha_D=2\eta/\kappa\neq0$, which provides the probe field $g_0\alpha_D$ on the $\ket{0}\leftrightarrow\ket{1}$ transition [cf.~Eq.~\eqref{eq:h_eff}].

For sufficiently strong driving $\Omega$, the system can enter a time-crystalline phase characterized by persistent oscillations. The transition is hardly visible from the time-averaged order parameter of Fig.~\ref{fig:mf-dynamics}(a). However, it is clearly identified in Fig.~\ref{fig:mf-dynamics}(b) by the finite temporal variance of the populations. We observe that, increasing the atom decay rate, $\Gamma$, progressively reduces the extent of the time-crystalline region. In particular, for $\Gamma=\kappa$ (see Supplemental Material \cite{SM}), the dark-state line intersects the time-crystal phase. In this coexistence region, the dynamics seems to preferentially evolve toward the oscillatory time-crystalline phase. \\

\begin{figure*}[t]
  \centering
  \includegraphics[width=\textwidth]{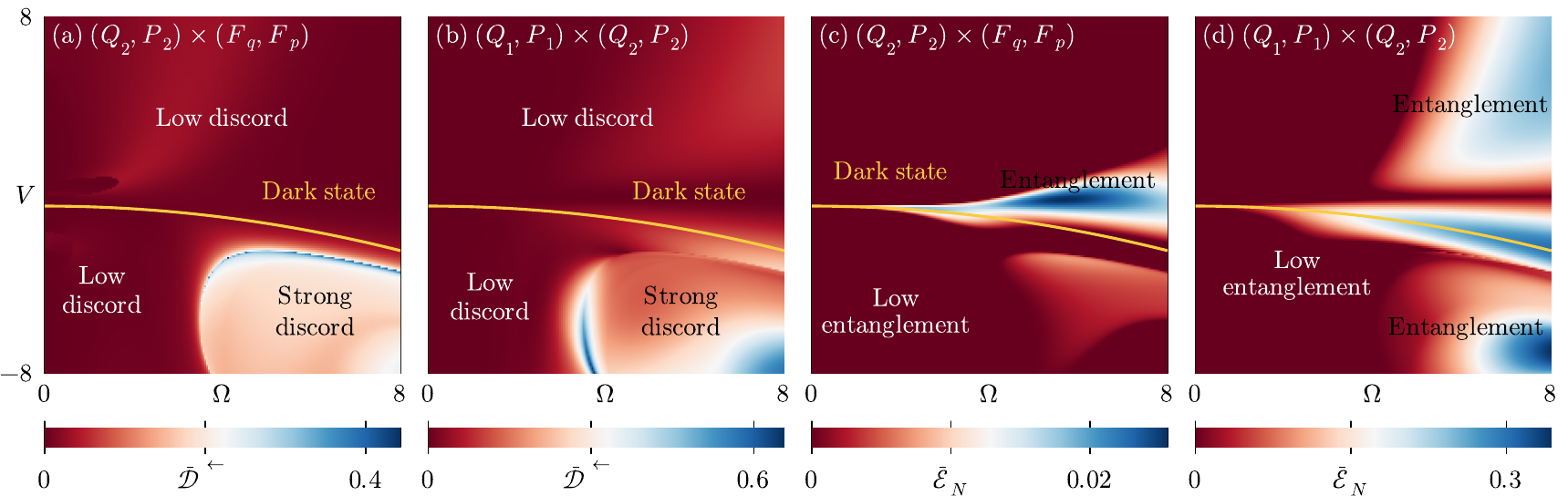}
  \caption{\textbf{Quantum correlations across the phase diagram. }
     (a) The time-averaged quantum discord $\bar{\mathcal D}^\leftarrow$ between the second emergent atomic mode and the cavity, considered for measurements on the cavity. The dark state is indicated by the yellow lines in all panels and satisfies $V=V_D$ given by Eq.~\eqref{eq:V_dark}. All panels are shown as functions of the interaction strength $V$ and the drive $\Omega$ in units of $\kappa$. While the stationary phase exhibits only low discord, the time-crystalline regime shows finite discord and
    atom-cavity entanglement. (b) The time-averaged quantum discord $\bar{\mathcal D}^\leftarrow$ between the first and second emergent atomic modes, considered for measurements on the second mode, is shown. They also feature low discord in the stationary regime, but have finite discord inside the time-crystal phase and close to its boundary. (c) The time-averaged logarithmic negativity $\bar{\mathcal{E}}_N$ between the second atomic mode and the cavity. In the stationary state, especially close to the dark state, comparatively strong entanglement can be seen. (d) The time-averaged logarithmic negativity $\bar{\mathcal{E}}_N$ between the first and second atomic modes. In the phase transition region from stationary to time-crystal, very low entanglement can be seen, while inside the time crystal, entanglement is present. 
    The chosen parameters are $\eta=\Delta_1=\Delta_2=g_0= \kappa, \Gamma=2 \kappa$. For the time average, we consider $t_{\rm fin}\kappa= 10^4 $ and $T\kappa=500$.  Modes are labelled by decreasing symplectic eigenvalue of the commutation matrix $s$, equivalently by the pair of natural levels they connect. Each point starts from all atoms in the ground state $\ket{0}$ and an empty cavity such that fluctuations are uncorrelated.}
  \label{fig:corell-disc}
\end{figure*}

\noindent \textbf{Emergent quantum  correlations.---}
Our model allows for a rigorous analysis of fluctuations beyond mean-field theory. To this end, we study quantum fluctuation operators~\cite{goderis1989,goderis1990,narnhofer2002,Benatti2018}, which, unlike mean-field observables, retain a quantum character in the thermodynamic limit.
For convenience, we consider Hermitian collective operators.
For the atomic degrees of freedom, we  use the basis of Gell-Mann matrices~\cite{GellMann1962}. We therefore define the collective variables $m_{a}^{N}=\frac{1}{N}\sum_{n=1}^{N}\lambda_{a}^{(n)}$ ($a=1,\dots,8$). Physically, the Gell-Mann matrices, defined in Eqs.~\eqref{eq:gellman-intro1}--\eqref{eq:gellman-intro3} of the Supplemental Material~\cite{SM}, have a transparent meaning. Six of them describe the coherences between pairs of levels, in analogy with the $x$ and $y$ Pauli matrices, while the others describe population imbalance, in analogy with the $z$ Pauli matrix.
For the light field, we introduce the Hermitian rescaled  operators $m_x^N=x/\sqrt{N}$ 
($x\in\{q,p\}$), where the quadratures ${q=\frac{a+a^\dagger}{\sqrt{2}}}$ and $p=\frac{a-a^\dagger}{i\sqrt{2}}$ satisfy $[q,p]=i$. Using these operators, we define quantum fluctuations as 
\begin{align}
F_{\mu}^N=\sqrt{N}\left(m_{\mu}^N-\langle m_{\mu}^N\rangle\right),\qquad \mu\in\{1,\dots,8,q,p\}.
\label{eq:fluctu}
\end{align} 
In the large-$N$ limit, these operators generate a bosonic algebra, implying that the atom fluctuations themselves acquire effective canonical commutation relations. The latter are fully characterized by the antisymmetric matrix $s$, as $[F_{ \mu},F_{ \nu}]=i\,s_{\mu\nu}$, with  (${ \mu},{ \nu}=1,2,\dots 8$)
\begin{align}
s_{\mu \nu}
=2\sum_{{ \xi}=1}^{8}
f^{\mu \nu \xi}\, m_{ \xi} ,
\label{eq:comm_matrix}
\end{align}
where $f^{\mu \nu \xi}$ are the structure constants of the Gell-Mann algebra. The commutation relations of the atom fluctuations thus explicitly depend on the macroscopic observables $m_{ \xi}$. As a consequence, the effective bosonic structure of the fluctuations is dynamical, evolving in time together with the mean-field behavior. To identify the relevant collective fluctuation modes at each time, we transform the antisymmetric matrix $s$ into its standard (degenerate) symplectic form through an appropriate rotation and rescaling \cite{Benatti2018}. The resulting nonzero symplectic eigenvalue pairs then define the effective bosonic modes, at most three $(Q_1,P_1),(Q_2,P_2),(Q_3,P_3)$, emerging from the atom ensemble. In practice, each of these modes is associated with a pair of eigenlevels, the \emph{natural levels}, of the single-atom density matrix described by the mean-field order parameters. We refer to quantum correlations between modes associated with distinct pairs of
natural levels as \emph{interlevel} correlations. The modes are ordered by their symplectic eigenvalues in decreasing absolute-value order. On the dark-state line, the single-atom state is pure and there are two unoccupied natural levels. Two atomic modes then have equal symplectic eigenvalues and are not uniquely defined. Here, we identify them using a standard dark- and bright-state basis~\cite{SM}.

Having identified the relevant collective observables, we  characterize the covariance matrix
\begin{align}
\Sigma_{ \mu \nu}
=\frac{1}{2}\langle\{F_{ 
\mu},F_{ \nu}\}\rangle ,
\end{align}
constructed from the fluctuation operators 
$(F_1,\dots,F_8,F_q,F_p)$. In the thermodynamic limit, the covariance matrix obeys the equation \cite{heinosaari2010,Boneberg2022,Mattes2023}
\begin{align}
\dot{\Sigma}(t)
=\Sigma(t) G^T
+ G\,\Sigma(t)
+\ W \,  . 
\label{eq:timeevol-covar}
\end{align}
This has the form of a Gaussian open-system dynamics for bosonic modes \cite{heinosaari2010}, which guarantees that initial states with Gaussian fluctuations preserve this property throughout the evolution. In particular, $G$ denotes the drift matrix and $ W$ the diffusion one, both depending on the system parameters and on instantaneous values of the macroscopic observables. 

To analyze bipartite correlations, we apply to the covariance matrix the same rotation and rescaling transformations used to bring the symplectic matrix $s$ into its standard form. In this way, the covariance matrix is expressed in terms of the normal modes. We then focus on reduced $4\times4$ covariance matrices of appropriately chosen modes and characterize correlations and entanglement using standard tools \cite{Simon2000,Henderson_2001,Wolf2003,Vidal2002,Adesso2010,Giorda2010,Adesso2014}. 

The key findings of our analysis are reported in Fig.~\ref{fig:corell-disc}. In panel (a), we show the quantum discord between the second emergent  mode of the atoms  and the cavity. This correlation is stronger in the time-crystal regime (where the quantity is averaged over time) than in the stationary one. 
In Fig.~\ref{fig:corell-disc}(b), we show quantum correlations between two emergent bosonic modes of the atom ensemble. Here, we also see that these modes can display quantum discord, with particularly high values in the time-crystalline phase. In Fig.~\ref{fig:corell-disc}(c), we show entanglement between the second atomic fluctuation mode and the cavity field. We observe that entanglement is stronger in the stationary phase in a regime of relatively weak interaction strength $V$ and, for moderate $\Omega$, close to the dark-state regime.
Fig.~\ref{fig:corell-disc}(d)  illustrates entanglement between two quantum fluctuations originating from the atom ensemble. These modes are more entangled both close to the dark-state regime and in the time-crystal phase.

At first sight, the presence of entanglement and correlations between the quantum fluctuations of the atoms and those of the cavity in the dark-state regime seems to contradict the mean-field picture.
In this picture, the order parameters describe the atoms as being in a pure product state that does not emit, so that atoms and cavity are uncorrelated. Quantum fluctuations, however, provide a different view of the state. They show that atoms and cavity are quantum correlated and, evaluated exactly on the dark-state line, that the reduced state of the atoms is not pure \cite{SM}. Even the full quantum state of the atoms and the cavity is mixed \cite{SM}, indicating that the system is not even fully decoupled from its environment. The characterization provided by quantum fluctuations, therefore, demonstrates that the atom state is actually not pure. This effect is due to the Rydberg interactions. For $V=\Delta_2=0$ the mean-field product state is an exact stationary state for any $N$, and the state is dark at all levels. With interactions the two descriptions, the mean-field and the quantum-fluctuation ones, differ but  are not in contradiction. They provide equally exact characterizations of the same state on two different sets of observables, and only one of them sees the state as dark. \\

\noindent \textbf{Discussion.---}
We have investigated a driven-dissipative ensemble of three-level Rydberg atoms coupled to an optical cavity, characterizing its nonequilibrium phases through both mean-field order parameters and quantum fluctuations. The multilevel structure gives rise to several emergent fluctuation modes, which we found to be entangled with the cavity field and with each other, a form of interlevel entanglement with no counterpart in two-level atom ensembles.
Beyond the specific results, the central point of our study is the following:
mean-field order parameters cannot certify the purity of a many-body state, as they only probe single-body averages.
Purity, in contrast, is a property of the full quantum state and quantum fluctuations, which encode correlations beyond mean field, are relevant to determine it. 
The dark-state phase studied here is a concrete example in which the two frameworks give different perspectives, and one may expect the same to occur wherever emergent dark states arise in many-body settings.

Rydberg atoms have been coupled to optical cavities in several experiments~\cite{Jia2016,Sheng2017,Vaneecloo2022,Suarez2022}, and for the parameters of the setup of Ref.~\cite{Suarez2022} both the dark state and the time-crystal phase are within reach~\cite{SM}. Such setups thus provide a platform for probing correlations inaccessible to two-level ensembles. A natural next step is to understand how these quantum fluctuations can be measured directly, for instance combining homodyne detection of the cavity output field and collective measurements on the atoms.\\ 

\noindent \textbf{Code and Data availability.---} The code and data supporting the findings of this work are available on Zenodo~\cite{zenodo}.\\

\noindent \textbf{AI usage.---} The authors acknowledge the use of Claude Opus 5.5 (Anthropic) to assist with writing and refactoring the code for the numerical simulations and with editing parts of the manuscript. The authors verified and refined all outputs and take full responsibility for the content.\\

\noindent \textbf{Acknowledgments.---} We acknowledge funding from the Deutsche Forschungsgemeinschaft (DFG, German Research Foundation) under Germany's Excellence Strategy -- EXC-2111 -- 390814868, through the Research Unit FOR 5413, Grant No. 465199066, and through the Research Unit FOR 5522, Grant No. 499180199. This work is supported by ERC grant OPEN-2QS (Grant No. 101164443). This work was supported by the QuantERA II programme (project CoQuaDis, DFG Grant No. 532763411) that has received funding from the EU H2020 research and innovation programme under GA No. 101017733.

\bibliography{biblio.bib}

\onecolumngrid
\newpage

\setcounter{equation}{0}
\setcounter{page}{1}

\setcounter{figure}{0}
\setcounter{table}{0}
\makeatletter
\renewcommand{\theequation}{S\arabic{equation}}
\renewcommand{\thefigure}{S\arabic{figure}}
\renewcommand{\thetable}{S\arabic{table}}
\renewcommand{\theHfigure}{S\arabic{figure}}
\renewcommand{\theHtable}{S\arabic{table}}
\setcounter{secnumdepth}{1}

\begin{center}
{\Large SUPPLEMENTAL MATERIAL}
\end{center}
\begin{center}
\vspace{0.8cm}
{\Large Mixed dark states in  multilevel cavity-atom systems}
\end{center}
\begin{center}
Paul Haffner$^{1}$, Robert Mattes$^{1}$, Sebastian Slama$^{2}$, Igor Lesanovsky$^{1,3}$ and Federico Carollo$^{4}$
\end{center}
\begin{center}
$^1${\em Institut f\"ur Theoretische Physik, Universit\"at T\"ubingen,}\\
{\em Auf der Morgenstelle 14, 72076 T\"ubingen, Germany}\\
$^2${\em Center for Quantum Science and Physikalisches Institut, Universit\"at T\"ubingen, }\\
{\em Auf der Morgenstelle 14, 72076 T\"ubingen, Germany}\\
$^3${\em School of Physics and Astronomy and Centre for the Mathematics and Theoretical Physics of Quantum Non-Equilibrium Systems, The University of Nottingham, Nottingham, NG7 2RD, United Kingdom}\\
$^4${\em Dipartimento di Fisica, Sapienza Università di Roma,}\\
{\em Piazzale Aldo Moro 5, 00185 Rome, Italy}
\end{center}
\section{Effective Hamiltonian and mean-field equations}
\label{sec:app:eom:three}
In this section, we provide details on the derivation of the effective Hamiltonian introduced in the main text [cf. Eqs.~\eqref{eq:H0}-\eqref{eq:Hint}] and the resulting mean-field equations. The Hamiltonian in the un-rotated frame reads
\begin{align}
    H =& H_{\mathrm{cav}} + H_{\mathrm{at}} + H_{\mathrm{int}} + H_{\mathrm{las}} + H_{\mathrm{at\text{-}at}} + H_{\mathrm{pump}},
\end{align}
which, in the same order, and using $\hbar=1$ corresponds to
\begin{align}
H
&=
\omega_{\mathrm{cav}}\, a^\dagger a
+ \sum_k\Bigl(\omega_1\,\sigma_{11}^{(k)}+\omega_2\,\sigma_{22}^{(k)}\Bigr)
\nonumber\\
&\quad
+ \frac{g_0}{\sqrt{N}} \sum_k\Bigl(\sigma_{01}^{(k)}+\sigma_{10}^{(k)}\Bigr)\,(a+a^\dagger)
+ \Omega \sum_k\Bigl(\sigma_{12}^{(k)}+\sigma_{21}^{(k)}\Bigr)\cos(\omega_{\mathrm{las}} t)
\nonumber\\
&\quad
+\frac{V}{N}\sum_{k\neq m}\sigma_{22}^{(k)}\sigma_{22}^{(m)}
+ i\sqrt{N}\eta\Bigl(a^\dagger e^{-i\omega_{\mathrm{cav}} t}-a e^{i\omega_{\mathrm{cav}} t}\Bigr).
\end{align}
The rotation, leading to the effective Hamiltonian $H_\text{eff}$, from $H_0$ (Eq.~\eqref{eq:H0}) and $H_\text{int}$ (Eq.~\eqref{eq:Hint}) is given by
\begin{align}
\label{eq-U}
    Z
    =&\,e^{i\omega_{\mathrm{cav}} a^\dagger a\, t}
    \otimes
    \prod_k
    e^{i\omega_{\mathrm{cav}} \sigma_{11}^{(k)}\, t}
    \cdot
    e^{i(\omega_{\mathrm{cav}}+\omega_{\mathrm{las}})\sigma_{22}^{(k)}\, t}.
\end{align}
Inserting this rotation into $H_{\mathrm{eff}}=ZHZ^\dagger+i\frac{\partial Z}{\partial t}Z^\dagger$, yields the effective Hamiltonian. The Lindblad master equation (Eq.~\eqref{eq:timeevol}) was used to calculate the mean-field equations of motion, which read
\begin{align}
  \dot{\alpha}(t) =& -\frac{\kappa}{2}\,\alpha(t) - i g_0\,m_{01}(t) + \eta, \label{app:eq:eomfirst}\\
  \dot{m}_{00}(t) &= \Gamma\,m_{11}(t) + i g_0\!\left[m_{10}(t)\,\alpha(t) - m_{01}(t)\,\alpha^\dagger(t)\right],\\
  \dot{m}_{11}(t) &= -\Gamma\,m_{11}(t) + i g_0\!\left[m_{01}(t)\,\alpha^\dagger(t) - m_{10}(t)\,\alpha(t)\right] 
                   + \frac{i\Omega}{2}\!\left[m_{21}(t) - m_{12}(t)\right],\\
  \dot{m}_{22}(t) &= \frac{i\Omega}{2}\!\left[m_{12}(t) - m_{21}(t)\right],\\
  \dot{m}_{21}(t) &= -\frac{\Gamma}{2}\,m_{21}(t)
                   + i\!\left[(\Delta_2-\Delta_1)\,m_{21}(t) -  g_0\,m_{20}(t)\,\alpha(t)\right]
                   \\ \notag&+ i\!\left[\frac{\Omega}{2}\!\left(m_{11}(t)-m_{22}(t)\right) + 2V\,m_{21}(t)\,m_{22}(t)\right],\\
  \dot{m}_{01}(t) &= -\frac{\Gamma}{2}\,m_{01}(t)
                   + i\!\left[-\Delta_1\,m_{01}(t) +  g_0\!\left(m_{11}(t)-m_{00}(t)\right)\alpha(t) - \frac{\Omega}{2}\,m_{02}(t)\right],\\
  \dot{m}_{20}(t) &= i\!\left[\Delta_2\,m_{20}(t) + \frac{\Omega}{2}\,m_{10}(t) + 2V\,m_{20}(t)\,m_{22}(t) -  g_0\,m_{21}(t)\,\alpha^\dagger(t)\right].\label{app:eq:eomlast}
\end{align}
The chosen Gell-Mann representation is the following 
\begin{align}
\lambda_1^{(k)} &= \sigma^{(k)}_{01}+\sigma^{(k)}_{10}, &\label{eq:gellman-intro1}
\lambda_2^{(k)} &= -i(\sigma^{(k)}_{01}-\sigma^{(k)}_{10}), &
\lambda_3^{(k)} &= \sigma^{(k)}_{00}-\sigma^{(k)}_{11},
\\[1em]
\lambda_4^{(k)} &= \sigma^{(k)}_{02}+\sigma^{(k)}_{20}, &
\lambda_5^{(k)} &= -i(\sigma^{(k)}_{02}-\sigma^{(k)}_{20}), &
\lambda_6^{(k)} &= \sigma^{(k)}_{12}+\sigma^{(k)}_{21},
\\[1em]
\lambda_7^{(k)} &= -i(\sigma^{(k)}_{12}-\sigma^{(k)}_{21}), &
\lambda_8^{(k)} &= \frac{1}{\sqrt{3}}
\left(
\sigma^{(k)}_{00}+\sigma^{(k)}_{11}-2\sigma^{(k)}_{22}
\right).\label{eq:gellman-intro3}
\end{align}
The mean-field equations transformed into the Gell-Mann and quadrature representation read
\begin{align}
\dot{m}_q &= -\frac{\kappa}{2}\,m_q \;+\; \frac{ g_0}{\sqrt{2}}\;m_{2}
        \;+\; \sqrt{2}\,\mathrm{Re}\,\eta,\\[4pt]
\dot{m}_p &= -\frac{\kappa}{2}\,m_p \;-\; \frac{ g_0}{\sqrt{2}}\;m_{1}
        \;+\; \sqrt{2}\,\mathrm{Im}\,\eta,\\[8pt]
\dot{m}_{1} &= -\frac{\Gamma}{2}m_{1}
        \;+\;\Delta_{1}m_{2}
        \;+\;\frac{\Omega}{2}m_{5}
        \;+\;\sqrt{2}\, g_{0}\,m_{3}\,m_p,\\
\dot{m}_{2} &= -\frac{\Gamma}{2}m_{2}
        \;-\;\Delta_{1}m_{1}
        \;-\;\frac{\Omega}{2}m_{4}
        \;-\;\sqrt{2}\, g_{0}\,m_{3}\,m_q,\\
\dot{m}_{3} &= -\Gamma m_{3}
        \;+\;\frac{\sqrt{3}\,\Gamma}{3}m_{8}
        \;+\;\frac{2\Gamma}{3}
        \;-\;\frac{\Omega}{2}m_{7}
        \;-\;\sqrt{2}\, g_{0}\!\left(m_{1}m_p-m_{2}m_q\right),\\[8pt]
\dot{m}_{4} &= \Delta_{2}m_{5}
        \;+\;\frac{\Omega}{2}m_{2}
        \;-\;\frac{2}{\sqrt{3}}\,V\,m_{5}m_{8}
        \;+\;\frac{2}{3}V\,m_{5}
        \;-\;\frac{ g_{0}}{\sqrt{2}}\bigl(m_p\,m_{6}+m_q\,m_{7}\bigr),\\
\dot{m}_{5} &= -\Delta_{2}m_{4}
        \;-\;\frac{\Omega}{2}m_{1}
        \;+\;\frac{2}{\sqrt{3}}\,V\,m_{4}m_{8}
        \;-\;\frac{2}{3}V\,m_{4}
        \;-\;\frac{ g_{0}}{\sqrt{2}}\bigl(m_p\,m_{7}-m_q\,m_{6}\bigr),\\
\dot{m}_{6} &= (\Delta_{2}-\Delta_{1})m_{7}
        \;-\;\frac{\Gamma}{2}m_{6}
        \;-\;\frac{2}{\sqrt{3}}\,V\,m_{7}m_{8}
        \;+\;\frac{2}{3}V\,m_{7}
        \;+\;\frac{ g_{0}}{\sqrt{2}}\bigl(m_p\,m_{4}-m_q\,m_{5}\bigr),\\
\dot{m}_{7} &= (\Delta_{1}-\Delta_{2})m_{6}
        \;-\;\frac{\Gamma}{2}m_{7}
        \;+\;\frac{\Omega}{2}m_{3}\;-\;\frac{\sqrt{3}}{2}\Omega\,m_{8}
        \;+\;\frac{2}{\sqrt{3}}\,V\,m_{6}m_{8}
        \;-\;\frac{2}{3}V\,m_{6}\\
    &\qquad\qquad\qquad
        \;+\;\frac{ g_{0}}{\sqrt{2}}\bigl(m_p\,m_{5}+m_q\,m_{4}\bigr), \notag\\
\dot{m}_{8} &= \frac{\sqrt{3}}{2}\,\Omega\,m_{7}.
\end{align}

\section{Derivation of the dark-state condition}
\label{sec:darkstate}

Here we derive the dark-state condition~\eqref{eq:V_dark} by working 
directly with the mean-field equations~\eqref{app:eq:eomfirst}--\eqref{app:eq:eomlast}. 
This complements the compact argument given in the main text and makes 
explicit the role played by the collective interaction in stabilizing 
the dark state.
A dark stationary state is a pure state of the atomic ensemble that 
does not radiate. Since dissipation acts solely through the channel 
$\ket{1}\to\ket{0}$, the absence of emission requires that the 
intermediate level remain unpopulated. At the level of macroscopic 
observables this means
\begin{equation}
    \tilde m_{11}=\tilde m_{01}=\tilde m_{10}
    =\tilde m_{12}=\tilde m_{21}=0,
    \label{eq:dark_constraints}
\end{equation}
so that the only nonzero quantities are the populations 
$\tilde m_{00},\tilde m_{22}$ and the coherences 
$\tilde m_{02}=\tilde m_{20}^*$ on the $\{\ket{0},\ket{2}\}$ subspace.
The remaining task is to determine for which parameter values such a 
configuration is consistent with the stationarity of the mean-field 
equations. Three relations follow directly. First, 
Eq.~\eqref{app:eq:eomfirst} with $\tilde m_{01}=0$ fixes the cavity 
amplitude to
\begin{equation}
    \tilde\alpha_D=\frac{2\eta}{\kappa},
    \label{eq:alpha_dark}
\end{equation}
showing that the field is sustained entirely by the external drive 
and is insensitive to the atomic state. Second, stationarity of 
$\tilde m_{20}$ in Eq.~\eqref{app:eq:eomlast} reduces, under the 
constraints~\eqref{eq:dark_constraints}, to 
$(\Delta_2+2V\tilde m_{22})\,\tilde m_{20}=0$. A nontrivial dark state 
requires $\tilde m_{20}\neq 0$, which fixes
\begin{equation}
    \tilde m_{22}=-\frac{\Delta_2}{2V}.
    \label{eq:m22_from_interaction}
\end{equation}
Already at this stage the many-body character of the construction is 
visible: the Rydberg population is set by the ratio between the bare 
detuning and the collective interaction, with $V$ playing the role of 
an effective shift that compensates $\Delta_2$. Third, stationarity 
of $\tilde m_{01}$ gives, after using $\tilde m_{11}=0$ and inserting 
$\tilde\alpha_D$,
\begin{equation}
    \tilde m_{02}=-\frac{4 g_0\eta}{\Omega\kappa}\,\tilde m_{00}.
    \label{eq:m02_in_terms_of_m00}
\end{equation}
This relation encodes the destructive interference: the cavity-induced excitation pathway 
$\ket{0}\to\ket{1}$, with amplitude $\propto g_0\tilde\alpha_D\tilde m_{00}$, 
cancels against the laser-induced pathway $\ket{2}\to\ket{1}$, with 
amplitude $\propto\Omega\tilde m_{02}/2$. The cavity field 
$\tilde\alpha_D$ thus plays the role of the probe field in standard 
EIT, but is here generated self-consistently by the driven cavity 
rather than imposed externally.
Two further conditions close the system. Normalization gives 
$\tilde m_{00}+\tilde m_{22}=1$, and the purity of the dark state on 
the $\{\ket{0},\ket{2}\}$ subspace requires 
$|\tilde m_{02}|^2=\tilde m_{00}\tilde m_{22}$. Combining the purity condition with Eq.~\eqref{eq:m02_in_terms_of_m00} 
gives $\tilde m_{00}=A^2\tilde m_{22}$ with
\begin{equation}
    A\equiv\frac{\Omega\kappa}{4 g_0\eta},
\end{equation}
a dimensionless ratio comparing the strength of the atomic drive to 
that of the cavity drive. Together with the normalization, this 
yields the populations and coherence in closed form,
\begin{equation}
    \tilde m_{00}=\frac{A^2}{1+A^2},\qquad
    \tilde m_{22}=\frac{1}{1+A^2},\qquad
    \tilde m_{02}=\tilde m_{20}=-\frac{A}{1+A^2}.
    \label{eq:dark_populations}
\end{equation}
The two independent expressions for $\tilde m_{22}$, 
first by stationarity given by Eq.~\eqref{eq:m22_from_interaction} and 
Eq.~\eqref{eq:dark_populations} from purity, must agree. Equating 
them gives the dark-state condition
\begin{equation}
    V_D=-\frac{\Delta_2}{2}\!\left[
    \left(\frac{\Omega\kappa}{4 g_0\eta}\right)^{\!2}+1
    \right],
    \label{eq:Vdark_final}
\end{equation}
which reproduces Eq.~\eqref{eq:V_dark}. A dark state thus exists only 
along a specific manifold in parameter space, on which $V$ takes a 
prescribed quadratic dependence on the atomic Rabi frequency. The 
quadratic growth has a simple interpretation: increasing $\Omega$ 
strengthens the coupling to the lossy level $\ket{1}$, and the 
collective interaction must grow accordingly to maintain the 
interference cancellation.

The same condition can be recovered from the effective single-site 
Hamiltonian~\eqref{eq:h_eff} by demanding $h\ket{\psi}=0$ for 
$\ket{\psi}=c_0\ket{0}+c_2\ket{2}$. Indeed, $h\ket{\psi}$ has a 
component along $\ket{2}$ proportional to $\Delta_2+2V\tilde m_{22}$, 
which vanishes by Eq.~\eqref{eq:m22_from_interaction}, and a component 
along $\ket{1}$ proportional to $g_0\tilde\alpha_D c_0+\Omega c_2/2$, 
which vanishes once $c_0/c_2$ is identified with the ratio 
$\tilde m_{02}/\tilde m_{22}$ obtained above. The two derivations 
are therefore equivalent. The advantage of the present approach is 
that the role of $V$ and $\eta$ in self-consistently sustaining the 
dark state appears explicitly, whereas in the single-site picture 
this dependence is hidden inside the mean-field values entering $h$.

\section{Experimental parameters and overlapping regions}
First experiments have demonstrated the interaction of Rydberg atoms with optical cavities \cite{Jia2016, Sheng2017, Vaneecloo2022}, including experiments conducted by some of us~\cite{Suarez2022}.
The latter experiments can access the regimes explored in this work. The setup provides an optical cavity with single-atom coupling constant $g_0=(2\pi)\times\SI{500}{kHz}$, in which we typically trap $N=2\times10^{4}$ $^{87}$Rb atoms at a temperature of $T=\SI{20}{\mu K}$. The cavity linewidth is $\kappa=(2\pi)\times\SI{700}{kHz}$, and the atomic decay rate is $\Gamma=(2\pi)\times\SI{6}{MHz}.$ The cavity pump rate can be tuned from zero to values of $\eta\gg g_0,\kappa,\Gamma$. The  Rabi frequency $\Omega$ between $\ket{1}$ and $\ket{2}$ is limited by the choice of the Rydberg state $\ket{2}$ and the laser power. With $\SI{1}{W}$ output power of our laser and choosing $\ket{2}=43D_{5/2}$ for its strong negative Rydberg interaction strength as required for the observation of the time crystal, we expect a maximum value of $\Omega\lesssim (2\pi)\times\SI{30}{MHz}\sim 43\kappa$. In this state, the interaction strength at typical interatomic distance of $r=\SI{5}{\mu m}$ is $V/\hbar=\frac{C_6}{r^6}\approx-(2\pi)\times\SI{8}{MHz}=-80\kappa/7\approx-11.43\kappa$. In conclusion, most experimental parameters can be tuned to the regimes explored theoretically, the main restriction being  $\Gamma=60\kappa/7\approx8.57\kappa$, compared to $\Gamma=2\kappa$ in the main text.

\begin{figure}[t]
  \centering
  \includegraphics[width=\textwidth]{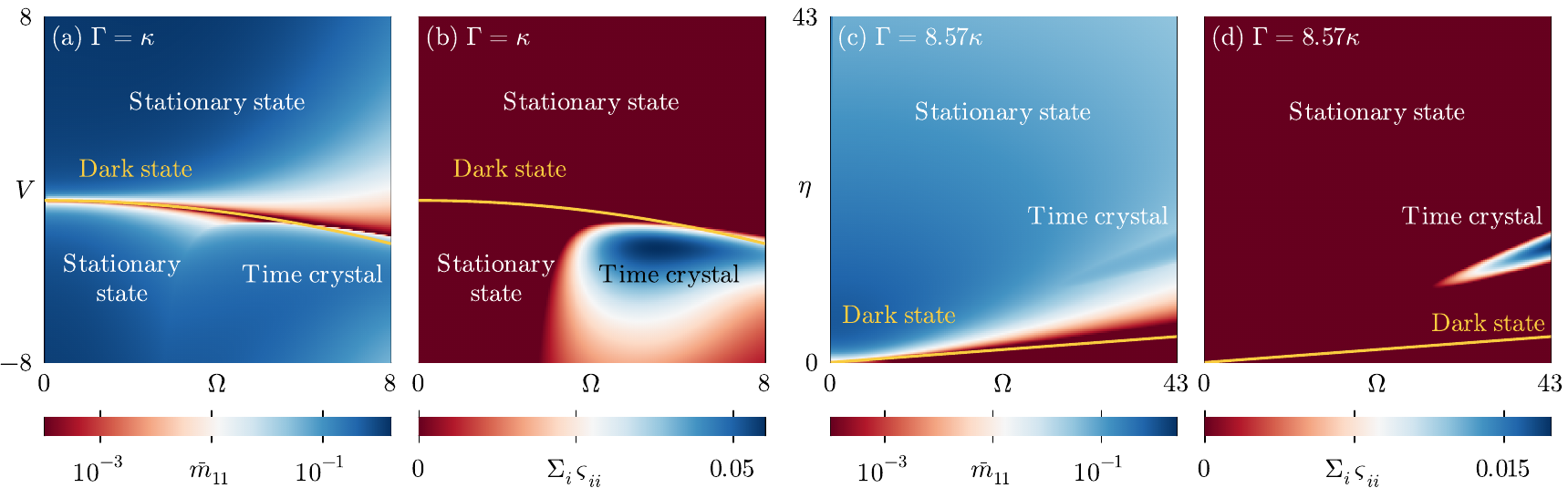}
  \caption{\textbf{Nonequilibrium phase diagram.}
  (a) Time-averaged population $\bar m_{11}$ as a function of $\Omega$ and $V$ displayed in log-scale. (b) Total temporal variance of the populations, $\sum_{i=0}^{2}\varsigma_{ii}$ (see main text), as a function of $\Omega$ and $V$. 
  The solid line indicates the dark-state condition in Eq.~\eqref{eq:V_dark}. In both panels, we have $\Gamma=\kappa$ and $g_0=\Delta_1=\Delta_2=\eta=\kappa$. (c) Time-averaged population $\bar m_{11}$ as a function of $\Omega$ and $\eta$ displayed in log-scale. (d) Total temporal variance of the populations, $\sum_{i=0}^{2}\varsigma_{ii}$, as a function of $\Omega$ and $\eta$. 
  The solid line indicates the dark-state condition in Eq.~\eqref{eq:V_dark}. In both panels, we have $\Gamma=60\kappa/7\approx8.57\kappa$, $g_0=5\kappa/7\approx0.71\kappa$, $\Delta_1=\Delta_2=\kappa$ and $V=-80\kappa/7\approx-11.43\kappa$, i.e., $\Gamma=(2\pi)\times\SI{6}{MHz}$, $g_0=(2\pi)\times\SI{500}{kHz}$ and $V=-(2\pi)\times\SI{8}{MHz}$ for $\kappa=(2\pi)\times\SI{700}{kHz}$. For the time average, we consider $t_{\rm fin}\kappa= 10^5 $ and $T\kappa=5000$, starting from all atoms in the ground state $\ket{0}$ and an empty cavity.}
  \label{fig:Fig1sm}
\end{figure}

To show that this restriction does not prevent the observation of the phases discussed in the main text, Fig.~\ref{fig:Fig1sm}(c,d) displays the mean-field phase diagram for these experimental parameters as a function of the two drive strengths, $\Omega$ and $\eta$, up to $43\kappa$. Both the dark-state line and the time-crystal phase are present in this regime. For comparison, Fig.~\ref{fig:Fig1sm}(a,b) shows the mean-field phase diagram for $\Gamma=\kappa$ and otherwise the parameters of the main text, which displays a region in which the dark-state line and the time-crystal phase overlap. 
\section{Time evolution of the covariance matrix}
\label{sec:covariance}
In this section we derive the equation of motion for the covariance
matrix $\Sigma$ given in Eq.~\eqref{eq:timeevol-covar} of the main
text. The strategy is to let the Lindblad generator $\mathcal{L}_N$
act on products of the fluctuation operators $F_\mu^N$ introduced in
Eq.~\eqref{eq:fluctu} and to evaluate the resulting expressions in the
thermodynamic limit. It is convenient to work with the unsymmetrized
two-point function \cite{Mattes2023,Carollo2022}
\begin{equation}
    C_{\mu\nu}=\lim_{N\to\infty}\langle F_\mu^N F_\nu^N\rangle ,
    \label{eq:twopoint}
\end{equation}
from which the covariance matrix follows by symmetrization,
\begin{equation}
    \Sigma_{\mu\nu}
    =\tfrac{1}{2}\langle\{F_\mu,F_\nu\}\rangle
    =\tfrac{1}{2}\bigl(C+C^T\bigr)_{\mu\nu}.
    \label{eq:cov_from_C}
\end{equation}
We therefore first compute the dynamics of $C$ and recover $\Sigma$ at
the very end through Eq.~\eqref{eq:cov_from_C}. Since the generator
splits into a unitary and a dissipative part, we treat the two
contributions separately and collect them at the end. A single
technical step precedes the calculation: the Hamiltonian must be
expressed through the macroscopic operators $m_\mu^N$, so that its
commutators with the fluctuations can be evaluated using the Gell-Mann
algebra. We therefore begin by rewriting $H$ in the
Gell-Mann/quadrature frame, and only then turn to the dynamics of the
fluctuations.
Inserting the decomposition of the atom operators $\sigma_{jk}$ into Gell-Mann
matrices [Eqs.~\eqref{eq:gellman-intro1}--\eqref{eq:gellman-intro3}] and
of the cavity operators into quadratures, the Hamiltonian in the rotating
frame takes the form
\begin{align}
    H^N
    =&\ N\Bigg[
        \Delta_1\Bigl(\tfrac{\mathcal{I}}{3}-\tfrac{1}{2}m_3^N
            +\tfrac{1}{2\sqrt{3}}m_8^N\Bigr)
        +\Delta_2\Bigl(\tfrac{\mathcal{I}}{3}-\tfrac{1}{\sqrt{3}}m_8^N\Bigr)
        \nonumber\\
    &\qquad
        +\frac{g_0}{\sqrt{2}}\bigl(m_1^N m_q^N+m_2^N m_p^N\bigr)
        +\frac{\Omega}{2}\,m_6^N+\sqrt{2}\,\eta\,m_p^N
        +V\Bigl(\tfrac{\mathcal{I}}{3}-\tfrac{1}{\sqrt{3}}m_8^N\Bigr)^{2}
      \Bigg].
    \label{eq:HN_collective}
\end{align}
Here, $\mathcal{I}$ denotes the single-atom identity. This is the Hamiltonian $H=H_0+H_{\rm int}$ of the main text [Eqs.~\eqref{eq:H0}--\eqref{eq:Hint}], merely re-expressed. To keep track of this structure it is natural to group
terms by their order in the macroscopic operators rather than by their physical origin, and we write
\begin{equation}
    H^N=H^N_{\rm lin}+H^N_{\rm quad},
    \label{eq:H_split}
\end{equation}
with
\begin{align}
    H^N_{\rm lin}=N\sum_{i=1}^{10}\omega_i\,m_i^N+N K,
    \qquad
    H^N_{\rm quad}=N\sum_{\mu,\nu=1}^{10}h_{\mu\nu}\,m_\mu^N m_\nu^N .
    \label{eq:Hlin_Hquad}
\end{align}
Here the indices $9$ and $10$ label the cavity quadratures $q$ and $p$,
the remaining ones the Gell-Mann components, and the coefficients read
\begin{align}
\omega_\mu
&=-\frac{\Delta_1}{2}\,\delta_{\mu,3}
   +\frac{1}{\sqrt{3}}\Bigl(\frac{\Delta_1}{2}-\Delta_2-\frac{2V}{3}\Bigr)\delta_{\mu,8}
   +\frac{\Omega}{2}\,\delta_{\mu,6}
   +\sqrt{2}\,\eta\,\delta_{\mu,p},\\
h_{\mu\nu}
&=\frac{V}{3}\,\delta_{\mu,8}\delta_{\nu,8}
   +\frac{g_0}{\sqrt{2}}\bigl(\delta_{\mu,1}\delta_{\nu,q}
   +\delta_{\mu,2}\delta_{\nu,p}\bigr),\\
K&=\frac{1}{3}\Bigl(\frac{V}{3}+\Delta_1+\Delta_2\Bigr).
\end{align}
The
splitting in Eq.~\eqref{eq:H_split} is organized by powers of the collective operators and does not coincide with the free/interaction decomposition of the main text. \\
The commutator of a fluctuation operator with a single macroscopic operator
scales as $[m_\mu^N,F_\nu^N]=\mathcal{O}(N^{-1/2})$ and therefore vanishes in
the thermodynamic limit. By contrast, the extensive combination
$N m_\mu^N=\sum_k\lambda_\mu^{(k)}$ that enters the Hamiltonian retains a
finite action,
\begin{equation}
    [N m_\mu^N,\,F_\nu^N]
    =2i\sum_\xi f^{\mu\nu\xi}\bigl(F_\xi^N+\sqrt{N}\,\langle m_\xi\rangle\bigr),
    \qquad \mu=1,\dots,8,
    \label{eq:Nscaling}
\end{equation}
which is $\mathcal{O}(1)$ on the fluctuation $F_\xi^N$.\\
Applying Eq.~\eqref{eq:Nscaling} to the linear part, and the
symplectic relation $[N m_x^N,F_\alpha^N]= i\sqrt{N}\,s_{x\alpha}$ for the
cavity indices $x=q,p$, we obtain
\begin{equation}
    i[H^N_{\rm lin},F_\alpha^N]
    =-2\sum_{i=1}^{8}\omega_i\sum_\gamma f^{i\alpha\gamma}
    \left(F_\gamma^N+\sqrt{N}\,\langle m_\gamma\rangle\right)
     -\sqrt{N}\sum_{i=9}^{10}\omega_i\,s_{i\alpha}.
\end{equation}
The contributions proportional to the identity, i.e.\ the terms $\propto\sqrt{N}\langle m_\gamma\rangle$ and the last term, do not contribute to the two-point function, since they multiply $\langle F_\beta^N\rangle=0$ when paired with a second fluctuation operator, we drop them in the following.
For the quadratic part the product rule
$[m_\mu^N m_\nu^N,F_\alpha^N]
   =m_\mu^N[m_\nu^N,F_\alpha^N]+[m_\mu^N,F_\alpha^N]m_\nu^N$
generates two structurally identical contributions, in which one
macroscopic operator is replaced by its mean-field value while the other
is commuted with $F_\alpha^N$,
\begin{align}
    i[H^N_{\rm quad},F_\alpha^N]
    =&-2\sum_{\nu}\sum_{\mu=1}^{8}h_{\mu\nu}\,m_\nu\,f^{\mu\alpha\gamma}F_\gamma
      -2\sum_{\mu}\sum_{\nu=1}^{8}h_{\mu\nu}\,m_\mu\,f^{\nu\alpha\gamma}F_\gamma
      \nonumber\\
    &-\sum_{\nu}\sum_{\mu=1}^{10}h_{\mu\nu}\,s_{\mu\alpha}F_\nu
      -\sum_{\mu}\sum_{\nu=1}^{10}h_{\mu\nu}\,s_{\nu\alpha}F_\mu .
\end{align}
Both commutators are linear in the fluctuation operators. Writing
$H^N=H^N_{\rm lin}+H^N_{\rm quad}$ throughout, we collect them into a
single drift matrix $P$ via $i[H^N,F_\alpha^N]=\sum_\gamma P_{\alpha\gamma}F_\gamma$.
Taking expectation values against a second fluctuation operator and using
$\langle F_\beta\rangle=0$ then yields, in the thermodynamic limit,
\begin{equation}
    \lim_{N\to\infty}\bigl\langle i[H^N,F_\alpha^N]\,F_\beta^N\bigr\rangle
        =(PC)_{\alpha\beta},
    \qquad
    \lim_{N\to\infty}\bigl\langle F_\alpha^N\,i[H^N,F_\beta^N]\bigr\rangle
        =(CP^T)_{\alpha\beta}.
    \label{eq:unitary_contrib}
\end{equation}

We turn to the dissipative part. For a jump operator $L$, we define the dissipator in the Heisenberg
picture as $\mathcal{D}[\mathcal{X}]=L^\dagger\mathcal{X}L
-\tfrac{1}{2}\{L^\dagger L,\mathcal{X}\}$, such that the two decay channels of Eq.~\eqref{eq:timeevol} correspond to
$\mathcal{D}_\kappa^N=\kappa\,\mathcal{D}\big|_{L=a}$ and
$\mathcal{D}_\Gamma^N=\Gamma\sum_k\mathcal{D}\big|_{L=\sigma_{01}^{(k)}}$.
The dissipator acts on a product of fluctuations as
\begin{align}
    \mathcal{D}[F_\alpha^N F_\beta^N]
    =F_\alpha^N\,\mathcal{D}[F_\beta^N]
    +\mathcal{D}[F_\alpha^N]\,F_\beta^N
    +[L^\dagger,F_\alpha^N]\,[F_\beta^N,L],
    \label{eq:diss_product}
\end{align}
that is, as two single-fluctuation dissipators plus a cross term. The
first two terms produce the drift contributions, while the cross term is
the source of diffusion. We evaluate the two decay channels in turn.

For the cavity loss one finds for the cross term
\begin{equation}
    \frac{N\kappa}{2}\,[m_p^N+i m_q^N,F_\alpha^N]\,[F_\beta^N,m_p^N-i m_q^N]
    =\bigl(-s^N D' s^N\bigr)_{\alpha\beta},
\end{equation}
with
\begin{equation}
   D'=\frac{\kappa}{2}
   \begin{bmatrix}
   \mathbb{O}_{8\times 8} & \mathbb{O}_{8\times2}\\[2pt]
   \mathbb{O}_{2\times8} & A
   \end{bmatrix},
   \qquad
   A=\begin{bmatrix}1 & i\\ -i & 1\end{bmatrix}.
\end{equation}
The two single-fluctuation terms give, in the thermodynamic limit,
\begin{equation}
    \lim_{N\to\infty}\bigl\langle\mathcal{D}_\kappa^N[F_\alpha^N]\,F_\beta^N\bigr\rangle
    =-\frac{\kappa}{2}\Bigl(\delta_{\alpha,p}\,\langle F_p F_\beta\rangle
       +\delta_{\alpha,q}\,\langle F_q F_\beta\rangle\Bigr)
    =(\zeta' C)_{\alpha\beta},
\end{equation}
and analogously
$\lim_{N\to\infty}\langle F_\alpha^N\,\mathcal{D}_\kappa^N[F_\beta^N]\rangle
   =(C\zeta'^{T})_{\alpha\beta}$,
where $\zeta'=-\tfrac{\kappa}{2}\,\mathrm{diag}(\mathbb{O}_{8},1,1)$ acts only
on the cavity quadratures and is symmetric, $\zeta'^{T}=\zeta'$.

For the atomic decay the jump operator is
$L_\Gamma^N=\sum_i\tfrac{1}{2}(\lambda_1^{(i)}+i\lambda_2^{(i)})$,
and the single-fluctuation dissipator reads
\begin{align}
    \mathcal{D}_{\Gamma}^N[F_\alpha^N]
    =\frac{\Gamma}{4\sqrt{N}}\sum_{c,i}\Bigl(
    &\,i\lambda^{(i)}_1\lambda^{(i)}_c f^{\alpha 1 c}
    +\lambda^{(i)}_2\lambda^{(i)}_c f^{\alpha 1 c}
    -\lambda^{(i)}_1\lambda^{(i)}_c f^{\alpha 2 c}
    +i\lambda^{(i)}_2\lambda^{(i)}_c f^{\alpha 2 c}
    \nonumber\\
    &+if^{1\alpha c}\lambda^{(i)}_c\lambda^{(i)}_1
    -f^{1\alpha c}\lambda^{(i)}_c\lambda^{(i)}_2
    +f^{2\alpha c}\lambda^{(i)}_c\lambda^{(i)}_1
    +if^{2\alpha c}\lambda^{(i)}_c\lambda^{(i)}_2\Bigr).
\end{align}
Using $\lambda_i\lambda_j=\tfrac{2}{3}\delta_{ij}\mathcal{I}
+(d_{ijk}+if^{ijk})\lambda_k$ and taking the thermodynamic limit, the terms $\propto\delta_{ij}\mathcal{I}$ (with $\mathcal{I}$ the single-atom identity, as in Eq.~\eqref{eq:HN_collective}) drop because they multiply
$\langle F_\beta\rangle=0$, and one is left with
\begin{align}
\lim_{N\to\infty}\bigl\langle\mathcal{D}_\Gamma^N[F_\alpha^N]\,F_\beta^N\bigr\rangle
=\frac{\Gamma}{4}\sum_{c,k=1}^{8}\Bigl[\,
  & i f^{\alpha 1 c}\bigl(d_{1ck}+if^{1ck}\bigr)
  + f^{\alpha 1 c}\bigl(d_{2ck}+if^{2ck}\bigr)
  \nonumber\\
  & - f^{\alpha 2 c}\bigl(d_{1ck}+if^{1ck}\bigr)
  + i f^{\alpha 2 c}\bigl(d_{2ck}+if^{2ck}\bigr)
  \nonumber\\
  & + i f^{1\alpha c}\bigl(d_{c1k}+if^{c1k}\bigr)
  - f^{1\alpha c}\bigl(d_{c2k}+if^{c2k}\bigr)
  \nonumber\\
  & + f^{2\alpha c}\bigl(d_{c1k}+if^{c1k}\bigr)
  + i f^{2\alpha c}\bigl(d_{c2k}+if^{c2k}\bigr)\Bigr]
  \langle F_k F_\beta\rangle
  \equiv(QC)_{\alpha\beta},
\end{align}
which defines the atomic drift matrix $Q$; the mirror term gives
$\lim_{N\to\infty}\langle F_\alpha^N\,\mathcal{D}_\Gamma^N[F_\beta^N]\rangle
   =(CQ^{T})_{\alpha\beta}$. The cross term of Eq.~\eqref{eq:diss_product}
for the atomic channel evaluates, again with the product rule for the
Gell-Mann matrices, to 
\begin{align}
   \lim_{N\to\infty}\Bigl\langle\Gamma\,
   \bigl[\tfrac{1}{2}(\lambda_1-i\lambda_2),F_\alpha^N\bigr]
   \bigl[F_\beta^N,\tfrac{1}{2}(\lambda_1+i\lambda_2)\bigr]\Bigr\rangle
   =\Gamma\sum_{c,d}\Bigl(\tfrac{2}{3}\delta_{cd}
     +\langle m_k\rangle(d_{cdk}+if^{cdk})\Bigr)
     f^{\dagger}_{\alpha c}f_{\beta d}
   \equiv Z'_{\alpha\beta},
\end{align}
where we introduced the shorthand $f_{\alpha c}=f^{1\alpha c}+if^{2\alpha c}$
and used the antisymmetry of the structure constants. Collecting the three
pieces, the atomic channel contributes
$\lim_{N\to\infty}\langle\mathcal{D}_\Gamma^N[F_\alpha^N F_\beta^N]\rangle
   =(QC+CQ^{T}+Z')_{\alpha\beta}$.\\
Collecting all contributions, we have
\begin{align}
    \lim_{N\to\infty}\langle i[H^N,F_\alpha^N F_\beta^N]\rangle
        &=(PC+CP^T)_{\alpha\beta},\\
    \lim_{N\to\infty}\langle \mathcal{D}_\kappa^N[F_\alpha^N F_\beta^N]\rangle
        &=(\zeta'C+C\zeta'^T-sD's)_{\alpha\beta},\\
    \lim_{N\to\infty}\langle \mathcal{D}_\Gamma^N[F_\alpha^N F_\beta^N]\rangle
        &=(QC+CQ^T+Z')_{\alpha\beta},
\end{align}
which, in the thermodynamic limit, yields the differential matrix equation
\begin{align}
    \dot{C}=(P+Q+\zeta')\,C+C\,(P+Q+\zeta')^T-sD's+Z'.
\end{align}
Symmetrizing according to Eq.~\eqref{eq:cov_from_C}, and using
$s^T=-s$, we arrive at the equation for the covariance matrix,
\begin{align}
    \dot{\Sigma}=G\Sigma+\Sigma G^T+W,
    \qquad
    G=P+Q+\zeta',
    \qquad
    W=Z-sDs,
\end{align}
with the symmetrized matrices $Z=\tfrac{1}{2}(Z'+Z'^{T})$ and
$D=\tfrac{1}{2}(D'+D'^{T})=\tfrac{\kappa}{2}\,
\mathrm{diag}(\mathbb{O}_{8},1,1)$, where the imaginary parts of $D'$
cancel. This reproduces Eq.~\eqref{eq:timeevol-covar} of the main text.

\section{Covariance matrix in the dark-state regime}
\label{sec:dark-covariance}

To characterize the quantum fluctuations beyond the semiclassical
mean-field description, we evaluate the stationary covariance matrix
$\Sigma_\infty$ around the dark-state mean-field solution
$\tilde m_D$. For each value of $\Gamma/\kappa$, the mean-field
fixed point and the corresponding covariance matrix are recalculated
with the macroscopic observables fixed to their dark-state values,
$V=V_D(\Omega,\eta)$. We use $\kappa$ as the frequency unit and fix the coupling to the experimental value
$g_0=5\kappa/7$, $\Delta_1=\Delta_2=\kappa$, and
$\eta=\kappa$. The drive is held at either $\Omega\approx13.36\kappa$, for which $V_D=-80\kappa/7$ equals the experimental interaction (the point of the dark-state line in Fig.~\ref{fig:Fig1sm}(c,d) at $\eta=\kappa$), or
$\Omega=\kappa$, while $\Gamma/\kappa$ is varied. Thus, the figure
compares the fluctuation properties along the dark-state line at two
fixed drive strengths.

For a Gaussian state of $n$ bosonic modes with covariance matrix
$\Sigma$, the purity is
\begin{equation}
    \mathcal{P}
    =\prod_{k=1}^{n}\frac{1}{2\nu_k}
    =\frac{1}{\sqrt{\det(2\Sigma)}},
    \label{eq:gaussian_purity}
\end{equation}
where $\nu_k$ are the symplectic eigenvalues of $\Sigma$. The atomic
fluctuation algebra also contains frozen directions, which do not
form bosonic modes. Accordingly, purities are evaluated using the
covariance matrix restricted to the relevant active modes.

\begin{figure}[tbp]
    \centering
    \includegraphics[width=\textwidth]{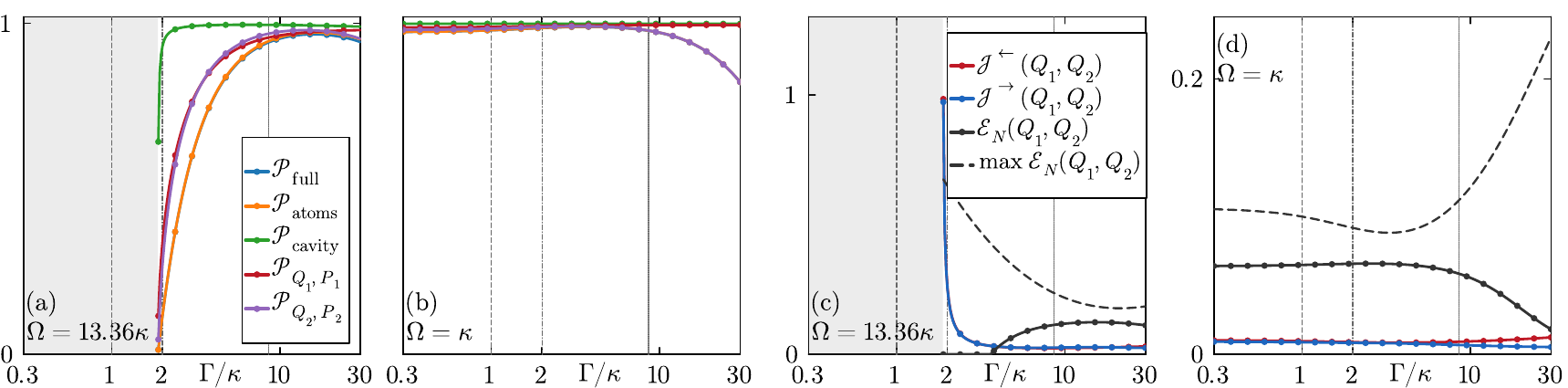}
    \caption{
    Purities, directional classical correlations, and logarithmic
    negativity along the dark-state line as functions of
    $\Gamma/\kappa$, for $\Omega\approx13.36\kappa$ (a,c) and
    $\Omega=\kappa$ (b,d). The fixed parameters are
    $\kappa=1$, $g_0=5\kappa/7$, $\Delta_1=\Delta_2=\kappa$, and
    $\eta=\kappa$. At each drive strength, the interaction is set to $V=V_D$
    giving $V_D=-80\kappa/7\approx-11.43\kappa$, the experimental interaction (Fig.~\ref{fig:Fig1sm}(c,d)), for $\Omega\approx13.36\kappa$ and
    $V_D=-0.56125\kappa$ for $\Omega=\kappa$.
    Panels (a,b) show the purity of the full system, the atomic and
    cavity subsystems, and the two emergent atomic modes
    $(Q_1,P_1)$ and $(Q_2,P_2)$. The gray-shaded region marks the
    unstable fixed-point regime. Panels (c,d) show
    $\mathcal{J}^{\leftarrow}(Q_1,Q_2)$,
    $\mathcal{J}^{\rightarrow}(Q_1,Q_2)$, and the logarithmic
    negativity $\mathcal{E}_N(Q_1,Q_2)$ for mode pair $(1,2)$, with mode~1 $=(\ket{D},\ket{1})$ and mode~2 $=(\ket{D},\ket{B})$ ($\mathcal{J}^{\leftarrow}$: measurement on mode~2). Dashed: largest $\mathcal{E}_N(Q_1,Q_2)$ over all choices of the two modes, $-\tfrac12\ln(4\mu_1\mu_2)$.
    The decay rate is sampled logarithmically over
    $0.3\leq\Gamma/\kappa\leq30$; vertical lines mark
    $\Gamma/\kappa=1$ (dashed; as in Fig.~\ref{fig:Fig1sm}(a,b)),
    $\Gamma/\kappa=2$ (dash-dotted; as in Figs.~\ref{fig:mf-dynamics} and~\ref{fig:corell-disc}),
    and the experimental value $\Gamma/\kappa=60/7\approx8.57$ (dotted),
    i.e.\ $\Gamma=(2\pi)\times\SI{6}{MHz}$ with $\kappa=(2\pi)\times\SI{700}{kHz}$.
    }
    \label{fig:purity_covariance}
\end{figure}

Figure~\ref{fig:purity_covariance}(a,b) shows the resulting purities
as functions of $\Gamma/\kappa$. For $\Omega\approx13.36\kappa$, the purities
vary substantially along the stable dark-state branch: the total and
atomic purities are reduced near the lower-$\Gamma$ edge and increase
towards unity at larger $\Gamma$. The cavity purity remains close to
unity over most of the displayed range, indicating that the reduced
purity of the full state is primarily associated with the atomic
fluctuations. The purities of the two emergent atomic modes,
$(Q_1,P_1)$ and $(Q_2,P_2)$, are also shown separately. For
$\Omega=\kappa$, all displayed purities remain close to unity over
the plotted range, apart from a decrease at the largest $\Gamma$. The gray-shaded region marks the unstable
fixed-point regime.

To identify the active atomic modes, we bring the atomic commutation
matrix $s_{\mathrm{at}}$ into canonical form. Since $i s_{\mathrm{at}}$
is Hermitian, its nonzero eigenvalues occur in pairs
$\pm\sigma_k$, with $\sigma_k>0$. Each pair defines an active mode.
For an associated complex eigenvector $v_k$, we form the real vectors
$a_k=\sqrt{2}\,\mathrm{Re}(v_k)$ and
$b_k=\sqrt{2}\,\mathrm{Im}(v_k)$ and rescale them by
$1/\sqrt{\sigma_k}$ to obtain the canonical coordinates $Q_k$ and
$P_k$. On the active subspace, the transformed commutation matrix then
has the standard symplectic form
$J_2=\begin{psmallmatrix}0&1\\-1&0\end{psmallmatrix}$, so that
$[Q_k,P_j]=i\delta_{kj}$. In the dark-state regime considered here,
two active atomic modes emerge. Their two nonzero eigenvalues are degenerate, $\sigma_1=\sigma_2=2$, because the two empty natural levels have equal population. Any orthonormal pair of levels orthogonal to $\ket{D}\propto A\ket{0}-\ket{2}$ is then an equally valid choice. While single-mode quantities and correlations between the two modes depend on this choice, quantities of the atoms as a whole do not. We fix the convention mode~1 $=(\ket{D},\ket{1})$ and mode~2 $=(\ket{D},\ket{B})$ with $\ket{B}\propto\ket{0}+A\ket{2}$, at both values of $\Omega$. This choice is not the limit of the modes next to the dark-state line, so the mode-resolved quantities of Fig.~\ref{fig:purity_covariance} do not continue those of Fig.~\ref{fig:corell-disc} across the line. The remaining four directions span
the zero-eigenvalue subspace of $s_{\mathrm{at}}$; we denote an
orthonormal basis for these frozen directions by
$c_1,\ldots,c_4$. Together with the cavity quadratures
$Q_{\mathrm{cav}}=F_q$ and $P_{\mathrm{cav}}=F_p$, these coordinates
define a basis for the full fluctuation vector.

Panels~\ref{fig:purity_covariance}(c,d) show the directional classical
correlations $\mathcal{J}^{\leftarrow}(Q_1,Q_2)$ and
$\mathcal{J}^{\rightarrow}(Q_1,Q_2)$, together with the logarithmic
negativity $\mathcal{E}_N(Q_1,Q_2)$ for the pair of emergent atomic
modes $(1,2)$. At $\Omega\approx13.36\kappa$, the correlation measures vary
strongly with $\Gamma/\kappa$, while at $\Omega=\kappa$ they remain
comparatively small across the plotted range. The logarithmic negativity is nonzero at $\Omega=\kappa$ and, at $\Omega\approx13.36\kappa$, for $\Gamma\gtrsim3.6\kappa$. Since these values depend on the choice of the modes, the dashed lines show the largest logarithmic negativity between the two atomic modes over all choices, $\max[0,-\tfrac12\ln(4\mu_1\mu_2)]$, where $\mu_1\le\mu_2$ are the two smallest eigenvalues of the atomic covariance matrix (vacuum $\tfrac12$)~\cite{Wolf2003}. It is set by the squeezing of the atomic fluctuations, present along the whole line ($2\mu_1<1$), and does not depend on the convention. Taken together, the
purities and mode-pair measures show that the collective fluctuations
need not be pure or uncorrelated, even when the macroscopic
observables are fixed to their dark-state values.

\end{document}